\documentclass[11pt]{article}
\pdfoutput=1
\usepackage{jcappub,natbib,float,comment,bm,placeins} 
\usepackage{soul}
\usepackage[dvipsnames]{xcolor}
\usepackage{tabularx}
\usepackage{amsfonts}
\usepackage{amssymb}
\usepackage{graphicx}
\usepackage{epsfig}
\usepackage{color}
\usepackage{multirow}
\usepackage{graphicx}
\usepackage{bigints}
\usepackage{todonotes,bm,etoolbox}
\usepackage{calligra}
\usepackage{hyperref}
\usepackage{makecell}
\usepackage{booktabs}
\usepackage{subfigure}
\usepackage[noabbrev]{cleveref}
\usepackage{ulem}

\crefname{equation}{eq.}{eq.}   
\Crefname{Equation}{Eq.}{Eqs.}

\def\be{\begin{equation}}
\def\ee{\end{equation}}
\def\ba#1\ea{\begin{align}#1\end{align}}

\newcommand{\bq}{\begin{eqnarray}}
\newcommand{\eq}{\end{eqnarray}}

\newcommand{\Om}{\Omega_m}

\newcommand{\pf}{P_{\rm fav}}

\title{On the prospect of identifying primordial black hole mergers in cosmic voids}
\author[a]{Titouan Lazeyras,}
\author[a,b,c]{Philippa S. Cole}
\affiliation[a]{Dipartimento di Fisica G. Occhialini, Universit\`a degli Studi di Milano-Bicocca, Piazza della Scienza 3, 20126 Milano, Italy}
\affiliation[b]{INFN, Sezione di Milano-Bicocca, Piazza della Scienza 3, 20126 Milano, Italy.}
\affiliation[c]{Astronomy Unit, School of Physical and Chemical Sciences,
Queen Mary University of London, London E1 4NS, United Kingdom}

\emailAdd{titouan.lazeyras@unimib.it}

\abstract{Next-generation ground-based gravitational wave detectors will be able to localise merger events to volumes small enough that they can be associated to cosmic voids in low-redshift galaxy catalogues. Since voids are underdense regions where galaxies are scarce, astrophysical black hole binary and neutron star binary merger rates are expected to be suppressed. Primordial black holes, meanwhile, are expected to follow the dark matter distribution which is less suppressed within cosmic voids than galaxies. This provides an opportunity to distinguish between astrophysical and primordial merger channels. Focusing on mass ranges where it is difficult to unambiguously distinguish between populations at low redshift, we show that any detection of a gravitational wave event that can be associated to a cosmic void would be disfavoured by astrophysical channels. Meanwhile, up to a few primordial black hole mergers per 10 years can be consistent with current observational constraints on their abundance.}

\begin{document}
\maketitle
\flushbottom


\section{Introduction}
\label{sec:intro}
Current ground-based gravitational wave (GW) detectors have observed almost 400 binary mergers \cite{LIGOScientific:2018mvr,LIGOScientific:2020ibl,KAGRA:2021vkt,theligoscientificcollaboration2026gwtc50observationssecondfourth} to date. The population is made up primarily of pairs of astrophysical black holes (ABHs) with masses $2.5-200\,{\rm M_\odot}$ merging up to redshift $z\sim1$. There are also two confirmed binary neutron star (BNS) mergers in the catalogue, although only the first - GW170817 \cite{Abbott_2017} - had an electromagnetic counterpart, as well as 3--4 neutron star - black hole (NSBH) binary mergers. Whilst the properties of the majority of these events are in line with expectations for each of the populations, there have also been some surprises. 

Notably, events GW190521 and GW231123 had component masses in the pair-instability mass gap which was previously thought should be un-populated, but is now potentially explainable via hierarchical mergers, see e.g. \cite{Gerosa:2017kvu, Gerosa_2021,Tong:2025wpz,antonini2026}. Furthermore, there have been multiple triggers consistent with sub-solar component masses \cite{gs41-4vhv,Magaraggia_2026,HAQUE2026141049,PRUNIER2024101582,MORRAS2023101285,Phukon_2026,lvkssm2023}, some of which have had false-alarm rates that would normally have surpassed the threshold to be accepted into the official catalogue. However, sub-solar mass black holes are not expected from standard astrophysical formation channels, and more caution is therefore required when analysing and classifying these events. Sub-solar mass compact objects could be attributed to low-mass neutron stars \cite{Piro2007, Chen2025, Metzger2024, Corman2026}, or to a new population entirely, such as primordial black holes (PBHs) (see e.g. \cite{Byrnes2025PBH} for recent reviews).

PBHs are black holes that could have formed at any mass in the very early universe, immediately after inflation, and would have survived until today if larger than $\sim10^{-18}\,{\rm M_\odot}$, modulo memory burden effects \cite{dvali2024memoryburdeneffectblack,alexandre2024newmasswindowprimordial}. Their properties mean that they would naturally contribute to the dark matter (DM) energy density of the universe, although they are constrained to make up only a fraction of the dark matter energy density today, except in the asteroid-mass range \cite{tinyakov2024primordialblackholesasteroid}. If such objects exist, it is possible that some of the events already observed are in fact PBHs. Without detections of an electromagnetic counterpart or measurements of non-zero tidal deformability parameters, both of which would be smoking-gun signatures of neutron stars, it is very difficult to concretely rule out PBHs as an explanation for a given gravitational wave observation.

Next generation gravitational wave detectors will be able to distinguish properties of these populations more clearly owing to their better sensitivities, meaning they can go after smoking gun signatures of non-astrophysical origins such as sub-solar mass measurements \cite{Franciolini_2023}. They will also be able to reach out to larger redshifts, beyond which merger rates from astrophysical objects of any variety are expected to be suppressed, almost entirely above $z\sim30$ \cite{Ng:2022}. To distinguish them from neutron stars, the improved high frequency sensitivity of future detectors will provide confident measurements of tidal deformability parameters $\Lambda$, where neutron stars are expected to have non-zero $\Lambda$, while for black holes $\Lambda=0$. Note that some classes of exotic compact objects exhibit non-zero tidal parameters, e.g. \cite{PhysRevD.107.124041,Russo_2026}.

However, given the enormous ramifications of a PBH detection claim, there is a higher burden of proof requiring additional and complementary signatures of primordial origin. In particular, this work focuses on signals from low-redshift ($z<0.5$) sources in the mass range $0.5-10\,{\rm M_\odot}$ where astrophysical origins cannot be ruled out from mass and redshift measurements alone. More precisely, we make use of the fact that next generation ground-based gravitational wave detectors such as Einstein Telescope (ET) \cite{Abac_2026} and Cosmic Explorer (CE) \cite{reitze2019cosmicexploreruscontribution} will be able to localise binary merger events with exquisite precision, owing to their improved sensitivities with respect to the current generation of detectors. This opens up the possibility to cross-correlate merger events with low-redshift galaxy catalogues from large surveys such as BOSS \cite{BOSS} or DESI \cite{DESI} to restrict to events localised within cosmic voids.

Cosmic voids are loosely characterised as underdense regions of the Cosmic Web. They have been widely used to constrain cosmology \cite{Nadathur:2016nqr,Hamaus:2016wka,Khoraminezhad:2021bdl,Correa:2022fmi,Contarini:2022mtu,Song:2025vjz}, gravity and dark energy \cite{Clampitt:2012,Cai:2014fma,Barreira:2015vra,Voivodic:2016kog,Hamaus:2016wka, Perico:2019obq, Verza:2022qsh,Mauland:2023eax,Takadera:2025ehm,Maggiore:2025mbp,Moretti:2025gbp,Moretti:2026dfz} and neutrino masses \cite{Verza:2022qsh,Mauland:2023eax,Vielzeuf:2023fqw,Thiele:2023oqf,Bayer:2024xfb,Maggiore:2025mbp,Xu:2026jzg}. The precise properties of voids depend on the tracer used to identify them, for example dark matter particles in simulations or observed galaxy populations, as well as the void finder itself. However, voids have robustly been shown to be, on average, more underdense in the galaxy field than in the dark matter field, especially in their central parts \cite{Patiri:2005, Sutter:2013, Sutter:2013DMV, Curtis:2024, Curtis:2025}. Given the expectation that PBHs follow the dark matter distribution, whilst astrophysical sources follow the galaxy distribution, studying the expected number of gravitational-wave signals coming from binaries within voids offers a potential distinguishing probe for these two channels. We investigate the merger rates expected from primordial black holes, astrophysical black holes and neutron stars from within cosmic voids, and calculate the detectable number of events using forecast sensitivities from Einstein Telescope and Cosmic Explorer, as well as existing and future void catalogues from BOSS and DESI respectively. We find that while the number of forecasted gravitational wave merger events from cosmic voids is low, detecting more than 3 events in 10 years would be disfavoured at the $5\sigma$ level by astrophysical channels, whilst remaining consistent with PBH merger rate predictions. This offers an additional signature for a class of objects whose origins are otherwise difficult to prove beyond reasonable doubt.

We note that the idea of exploiting cosmic voids to identify PBH merger events was already explored in \cite{Fakhry:2022zum}, where the PBH merger rate from cosmic voids was estimated from the late formation channel of PBH binaries (i.e. binaries forming in dark matter halos at low redshift). In this work, we use the early binary formation channel which dominates the expected merger rates and extensively discuss the detectability of such merger events, taking into account current observational measurements and constraints.

This paper is organised as follows: in \Cref{sec:loc} we present estimates for the localisation precision of binary merger events by ET+CE, and compare them to the distribution of void sizes in the BOSS survey. \Cref{sec:mergerR} presents the expected merger rates from primordial black holes, astrophysical black holes and neutron stars within voids. We discuss detection prospects in \Cref{sec:detectable}, comparing localisation errors from Fisher forecasts for astrophysical and primordial source populations with void surveys, and map these to event rates in \Cref{sec:events}. We conclude in \Cref{sec:concl}. Throughout the paper we assume a flat $\Lambda$CDM universe with the following parameters: $h=0.6831$, $\Om=0.29$, $\Omega_c=0.2607$, $n_s=0.9665$ and $\sigma_8=0.79$. 


\section{Localisation of PBH merger events and void size function}
\label{sec:loc}

In order to quantify how well we can expect to localise binary mergers in the mass range $[0.5,10]\,{\rm M_\odot}$ at low redshifts, where distinguishing between astrophysical and primordial origins is difficult, we perform a Fisher forecast with \texttt{GWFish} \cite{Dupletsa_2023} to estimate the 90\% sky localisation areas and redshift errors as a function of mass. We fix the redshift to 0.3, or equivalently a luminosity distance of $d_L=1.6$ Gpc according to our fiducial cosmology, so that we can compare sky localisations with typical cosmic void sizes in existing low redshift large galaxy catalogues. The injections use aligned spins with $\chi_{1z} = 0.5$ and $\chi_{2z} = 0.4$, corresponding to an effective inspiral spin $\chi_{\rm eff} = 0.491$ and we fix the inclination angle $\iota=90^\circ$ such that the sources are edge on. This last constraint minimises the error on the luminosity distance but not the sky localisation area. This provides a guide as to the localisation precision we can hope to achieve for an initial comparison with void sizes. We perform a full population study for each channel where we randomly sample the inclination angle in \Cref{sec:detectable}.

\begin{figure}
\centering
\begin{minipage}{0.49\textwidth}
\centering
\includegraphics[width=0.9\linewidth]{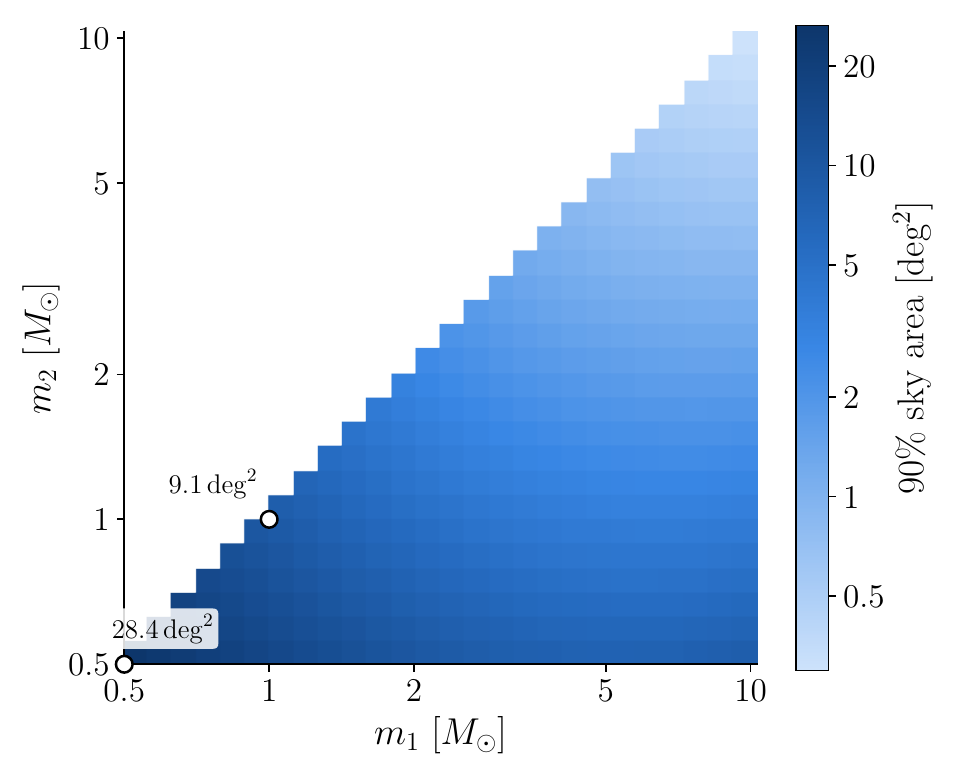}
\end{minipage}\hfill
\begin{minipage}{0.49\textwidth}
\centering
\includegraphics[width=0.9\linewidth]{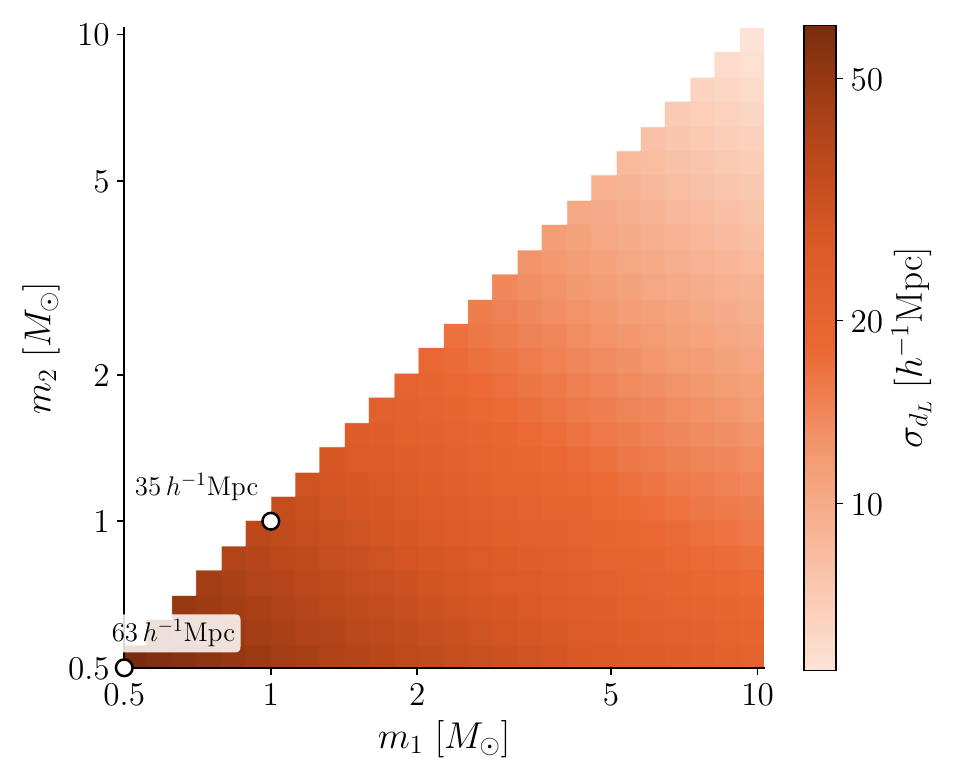}
\end{minipage}
\caption{Forecast 90\% sky localisation area (left) and $1\sigma$ luminosity-distance uncertainty (right) as a function of the source-frame component masses $m_1 \ge m_2$, for the network of ET-2L, two Cosmic Explorer detectors and LIGO-India. Sources are placed at $d_L = 1.6$\,Gpc ($z = 0.3$) with an edge-on orientation ($\iota = 90^\circ$) which optimises the $d_L$ error. Sources have aligned spins $\chi_{1z} = 0.5$, $\chi_{2z} = 0.4$. Each pixel shows the best of 50 random draws of sky position, polarisation angle, coalescence phase and coalescence time, all detected with network SNR $> 8$. The distance uncertainty is multiplied by $h = 0.6831$. Circles mark $m_1 = m_2 = 1\,M_\odot$ and $0.5\,M_\odot$, labelled with their sky area and distance error values respectively.}
\label{fig:mass_grid_localisation}
\end{figure}

We assume that the detectors ET-2L (two 15\,km L-shaped detectors in Sardinia and the Meuse-Rhine region, with arms misaligned by $45^\circ$, using the cryogenic low-frequency and high-frequency sensitivity curves of \cite{Branchesi:2023mws} and $f_{\rm min}=2$\,Hz), CE (40\,km in Idaho and 20\,km in New Mexico L-shaped detectors) and LIGO-India \cite{doi:10.1142/S0218271813410101} at O5 sensitivity are operating simultaneously (see \cite{Borhanian:2025uni} for the impact of timing delays between detectors on localisation metrics). We then perform 50 random draws across uniform priors on sky position, polarisation angle, coalescence phase, coalescence time, and plot the best of those fifty 90\% sky localisation areas in square degrees in the left panel of \Cref{fig:mass_grid_localisation} for each pair of source-frame masses with $m_1>m_2$. 
 
The localisation area decreases with mass, and we mark the value of the best localisation $28.4\,{\rm deg^2}$ of a $0.5-0.5\,{\rm M_\odot}$ binary system in \Cref{fig:mass_grid_localisation}, corresponding to a circular region of the sky with radius $44.0\,{\rm Mpc}/h$, and best localisation $9.1\,{\rm deg^2}$ of a $1-1\,{\rm M_\odot}$ binary system, corresponding to a circular region of the sky with radius $24.9\,{\rm Mpc}/h$. Since cosmic voids are three-dimensional objects, one must also assess the localisation precision along the line of sight, i.e. the error on $d_L$ which we denote as $\sigma_{d_L}$. We show the expected $\sigma_{d_L}$ for the same set of binaries and present the results in units of ${\rm Mpc}/h$ in the right panel of \Cref{fig:mass_grid_localisation}. The error on $d_L$ decreases with mass, and we again mark the values for $0.5-0.5\,{\rm M_\odot}$ and $1-1\,{\rm M_\odot}$ binary systems. Converting these to comoving Mpc$/h$, we obtain $\sigma_{d_L}=48.5\,{\rm Mpc}/h$ and $\sigma_{d_L}=26.9{\rm Mpc}/h$ respectively, meaning that we will in principle be able to localise sources at $z=0.3$ in near-spherical regions.

We now compare our estimates of localisation and distance errors with void sizes to show that events can be localised sufficiently well so as to be associated with a void in principle, before moving on to a full population Fisher study to understand realistic detection prospects later in \Cref{sec:detectable,sec:events}. To understand the potential for mapping GW events to voids, we compare the radii corresponding to the $d_L$ errors reported above at redshift 0.3 with the sizes of voids found in the galaxy distribution of the BOSS large redshift survey \cite{BOSS}. Since the inclination angle was chosen so as to optimise the $d_L$ error, we do not combine this with the sky localisation areas yet. 
 
\begin{figure}
\centering
\includegraphics[scale=0.6]{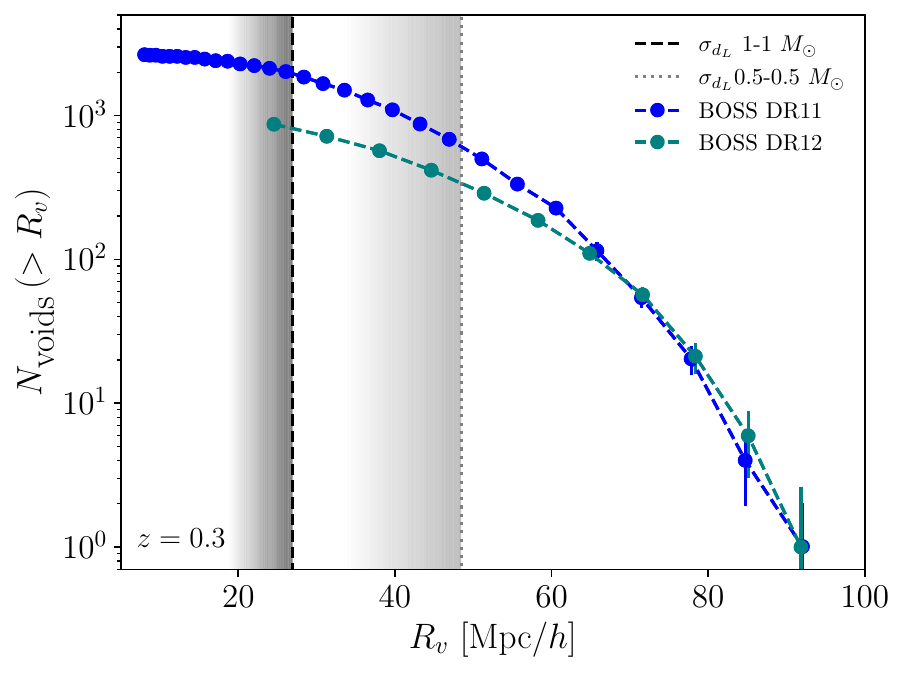}
\caption{Cumulative void size function (i.e. the cumulative number of voids as a function of their radius $R_v$) of BOSS DR11 (blue) and DR12 (teal) at $z\approx0.3$ (LOWZ). The dashed black and grey dotted vertical lines with shaded regions indicate the error on the luminosity distance $\sigma_{d_L}$ for two 1$M_\odot$ and two 0.5$M_\odot$ source masses at $z=0.3$ by CE+ET as presented in \Cref{fig:mass_grid_localisation}.}
\label{fig:vsf}
\end{figure}

\Cref{fig:vsf} presents the cumulative void size functions (VSFs) of BOSS DR11 and DR12 LOWZ at median redshift $z_{\rm med} \sim 0.3$ obtained from \cite{Nadathur:2016nqr} and \cite{Contarini:2022mtu} respectively. The vertical dashed and dotted lines with shaded area show the forecasted best-case $\sigma_{d_L}$ for merger events of two equal mass sources of $1M_\odot$ and $0.5 M_\odot$ respectively. 

\Cref{fig:vsf} shows that $\mathcal{O}(100)$ voids detected in BOSS LOWZ are larger than the localisation precision shown in  \Cref{fig:mass_grid_localisation}, meaning that it will be possible to localise systems with component masses larger than $0.5\,{\rm M_\odot}$ to within voids. This opens up the possibility to cross-correlate future CE+ET detections with void catalogues. Voids are, however, not totally empty, and we must therefore compare the expected merger rates within voids for astrophysical and primordial binaries as a function of their radial density. Since voids contain more dark matter than galaxies relative to the cosmic mean (e.g. \cite{Sutter:2013, Sutter:2013DMV, Ricciardelli:2014vga,Khoraminezhad:2021bdl}), PBH merger rates which follow the dark matter distribution will be differently weighted with respect to astrophysical compact object merger rates which follow the galaxy distribution, offering potential for distinguishing between channels. 

\section{Merger rates in voids}
\label{sec:mergerR}

We now calculate the total expected merger rates of compact objects inside voids from both astrophysical and primordial channels. 

\subsection{Binary astrophysical black hole merger rate}
For the total merger rate of astrophysical black holes across the full sky as a function of redshift, we use the rate inferred from the third LIGO-Virgo-KAGRA Gravitational-Wave Transient Catalog (GWTC-3)~\cite{Abbott_2023} for the \textsc{Power Law + Peak} mass model. The merger rate density is modelled as a power law in redshift
\begin{equation}
\mathcal{R}_{\rm ABH,tot}(z)=\mathcal{R}_0\,(1+z)^\kappa,
\label{eq:Rtot}
\end{equation}
with $\kappa=2.9$ and $\mathcal{R}_0=17^{+10}_{-7}\,{\rm Gpc^{-3}\,yr^{-1}}$ at $z=0$, which corresponds to the quoted rate in \cite{Abbott_2023} being between 17.9 - 44 ${\rm Gpc^{-3}\,yr^{-1}}$ at $z=0.2$.

Then, restricting to mergers within voids of radius $R_v$, we find the astrophysical black hole merger rate within voids as a function of the radial distance from the void centre $r$ and redshift
\be
\mathcal{R}_{{\rm ABH},v}(r,z,R_v)  = \mathcal{R}_{\rm ABH,tot}(z) \cdot f_{\rm{gal}, v} \cdot V_{\rm frac} (R_v) \cdot C_{{\rm gal},v}(r,R_v),
\label{eq:voidgalBHmerger}
\ee
where we adopt the fraction of galaxies residing in voids to be $f_{\rm{gal},v} = 0.09_{-0.02}^{+0.035}$ following \cite{Pan:2012,Curtis:2024,Curtis:2025}. $V_{\rm frac}$ is the fraction of the total volume of voids occupied by those with radius $R_v$, assuming they are spherical
\be
V_{\rm frac}(R_v) = \frac{\frac{4}{3} \pi R_v^3 n(R_v)}{\int_0^\infty \frac{4}{3} \pi R_v^3 n(R_v) {\rm d}R_v},
\label{eq:fv}
\ee
with $n(R_v)$ the number density of voids of radius $R_v$ that we directly get from the VSF shown in \Cref{fig:vsf}. The scale dependence enters \Cref{eq:voidgalBHmerger} via  $C_{{\rm gal},v}(r,R_v)$, which is the cumulative distribution function (CDF) of the void galaxy density profile $\rho_{{\rm gal},v}$ normalised such that $C_{{\rm gal},v}(r=R_v,R_v)=1$ 
\be
C_{{\rm gal},v}(r,R_v) = \frac{\int_0^r \rho_{{\rm gal},v}(r') {\rm d}r'}{\int_0^{R_v} \rho_{{\rm gal},v}(r') {\rm d}r'}.
\label{eq:defCDF}
\ee
We compute it using both simulated \cite{Sutter:2013} and observed galaxy density profiles \cite{Ricciardelli:2014vga}, see \Cref{fig:CDF}. 

\subsection{Binary neutron star merger rate}
We assume that neutron stars similarly follow the galaxy distribution inside voids, so the only difference for BNS with respect to \Cref{eq:Rtot} is the total merger rate, which is much less constrained owing to the small number of observed events. We use the range spanned by the GWTC-3 population models \cite{Abbott_2023}, $\mathcal{R}_{\rm BNS,tot}=10$--$1700\,{\rm Gpc^{-3}\,yr^{-1}}$, which assumes a merger rate density that is constant in comoving volume, and we assume it is constant in redshift. 

\subsection{Binary primordial black hole merger rate}
For the total differential PBH merger rate across the full sky at redshift 0, we use the two-body early-binary formation channel rate which is given by \cite{Raidal2019, VaskonenVeermae2020,
Nakamura1997,
Ioka1998, Sasaki2016, AliHaimoud2017, Raidal2024review}
\begin{equation}
\frac{\mathrm{d}\mathcal{R}_{\rm PBH, tot}(z=0)}{\mathrm{d}m_1\,\mathrm{d}m_2}
= \frac{1.6\times10^{6}}{\mathrm{Gpc^{3}\,yr}}\,
  f_{\rm PBH}^{\frac{53}{37}}
  \left(\frac{M}{M_\odot}\right)^{-\frac{32}{37}}
  \eta^{-\frac{34}{37}}\,
  S\big(\psi,f_{\rm PBH},M\big)\,
  \psi(m_1)\,\psi(m_2),
  \label{eq:EB}
\end{equation}
with $M=m_1+m_2$ and $\eta=m_1 m_2/M^2$. 
It depends on the mass function of PBHs \begin{equation}
  \psi(m)\;\equiv\;\frac{1}{f_{\rm PBH}}\frac{\mathrm{d}f_{\rm PBH}}{\mathrm{d}m}
  \,,
  \label{eq:massfunc}
\end{equation}
where $f_{\rm PBH}\equiv\rho_{\rm PBH}/\rho_{\rm DM}$ is the fraction of dark matter made up of PBHs, and the mass function is normalised to unity, $\int\psi(m)\,\mathrm{d}m=1$, so that
$\int (\mathrm{d}f_{\rm PBH}/\mathrm{d}m)\,\mathrm{d}m = f_{\rm PBH}$. We use log-normal mass functions parametrised by their width $\sigma$ and median mass $m_c$ \cite{DolgovSilk1993,Green2016}
\begin{equation}
  \psi(m) = \frac{1}{\sqrt{2\pi}\,\sigma m}
            \exp\!\left[-\frac{\ln^{2}(m/m_{c})}{2\sigma^{2}}\right],
  \label{eq:lognormal}
\end{equation}
throughout this work. $S\big(\psi,f_{\rm PBH},M\big)$ is the suppression factor which attempts to account for disruption to early-formed PBH binaries, which we calculate following eq. (2.35) in \cite{Raidal2019}. We assume that the redshift dependence of the PBH merger rate also follows a power law $\mathcal{R}_{\rm PBH,tot}(z)\propto(1+z)^\alpha$ with $\alpha=1.28$ \cite{MukherjeeSilk2021,MukherjeeMeinemaSilk2022}, which is used as an approximate fit for the explicit time-dependence which appears in the original version of \Cref{eq:EB}.

We note that there are also three-body \cite{Franciolini2022,Jedamzik2020} and late-time channels \cite{Bird2016,Korol2020,Kavanagh2018} which contribute to the PBH merger rate. However, in the mass range of interest where current constraints limit $f_{\rm PBH}\ll1$, these channels are sub-dominant so we do not consider them further here. A similar investigation into solar-mass PBHs from cosmic voids \cite{Fakhry:2022zum} only used the late-time channel with $f_{\rm PBH}= \left[0.1,1\right]$, however these values are strongly excluded by observations. Note that we do not consider mixed astrophysical-primordial merger rates, as this would also fall into the category of late-time binary formation which is suppressed for population number densities consistent with $f_{\rm PBH}\ll1$.

\begin{figure}
\centering
\includegraphics[scale=0.6]{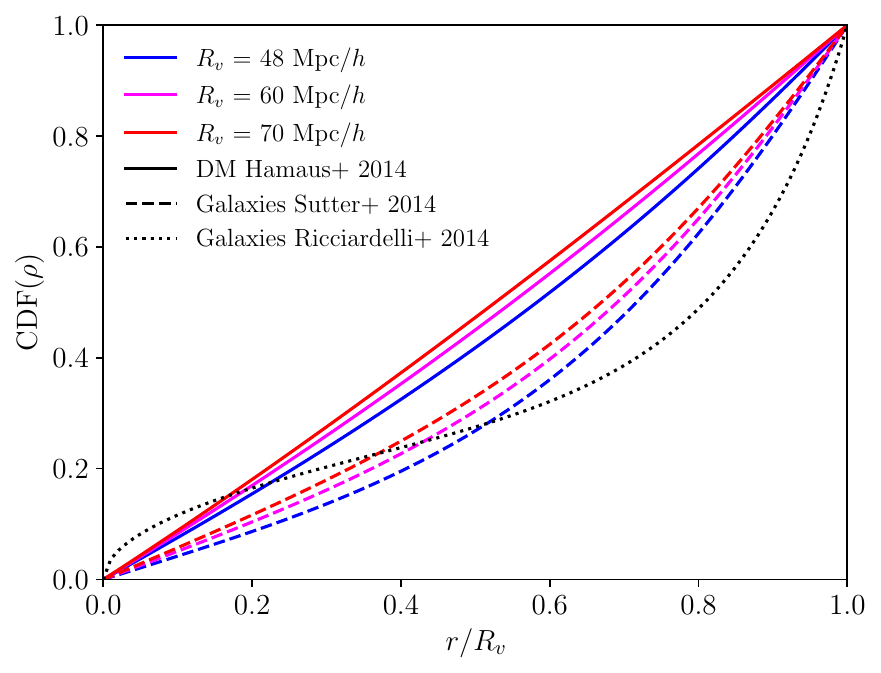}
\caption{Simulated cumulative distribution function (CDF) of the DM and galaxy density inside voids for various void radii (colour-coded). The CDFs are computed from the fit given in \cite{Hamaus:2014fma} with the best fit parameters given in \cite{Hamaus:2014fma} for DM and \cite{Sutter:2013} for galaxies. We also show constraints from the observed void galaxy density profile from \cite{Ricciardelli:2014vga} in dotted black. The DM CDF is larger than the galaxy CDF for all radii.}
\label{fig:CDF}
\end{figure}

In analogy with \Cref{eq:voidgalBHmerger}, the PBH merger rate in voids is given by
\be
\mathcal{R}_{{\rm PBH},v}(r, z,R_v) = \mathcal{R}_{\rm PBH,tot}(m_1,m_2,f_{\rm PBH},z) \cdot f_{{\rm DM},v} \cdot V_{\rm frac}(R_v) \cdot C_{{\rm DM},v}(r,R_v),
\label{eq:earlyR}
\ee
where $\mathcal{R}_{\rm PBH, tot}$ is found by integrating \Cref{eq:EB} over PBH masses $m_1$ and $m_2$ for a specified mass function, and corresponding $f_{\rm PBH}$ limits (which depend on the mass function width) are taken from \cite{Andres-Carcasona:2024wqk}. $f_{{\rm DM},v}$ is the fraction of dark matter inside voids for which we use $0.15\pm0.05$ \cite{Einasto:1994}, $V_{\rm frac}$ is again given by \Cref{eq:fv}, and $C_{{\rm DM},v}(r,R_v)$ is the CDF of the void dark matter density profile \cite{Sutter:2013,Hamaus:2014fma}. We plot this and compare it with the CDF for the galaxy density profile inside voids in \Cref{fig:CDF}. We notice that the cumulative dark matter density inside the void dominates that of the galaxy density at all radii, as expected.

This section has provided the total number of mergers in voids expected from astrophysical and primordial channels. We will now estimate what fraction of the total mergers inside voids will be localisable to a precision such that we are confident they originated from a void and can therefore be cross-correlated with void catalogues.

\section{Detectable merger rates in voids}
\label{sec:detectable}
We assess the detectability and localisability of GW mergers within voids for realistic astrophysical and primordial populations using Fisher forecasts with \texttt{GWFish}~\cite{Dupletsa_2023}.

We simulate $10^4$ binaries for each of three populations: ABHs, BNS, and PBHs. All sources are placed at $z=0.3$ ($d_L=1.6$\,Gpc), and the injected masses are redshifted by $(1+z)$. Sky positions are drawn uniformly on the sphere (right ascension $\alpha$ uniform on $[0,2\pi]$ and $\sin\delta$ uniform on $[-1,1]$), and binary orientations are isotropic ($\cos\iota$ uniform on $[-1,1]$). The polarisation angle $\psi$ is uniform on $[0,\pi]$, the coalescence phase $\phi_c$ is uniform on $[0,2\pi]$, and the coalescence times are spread uniformly over one year. All spins are aligned with the orbital angular momentum, so each spin is described by a single component, $\chi_{iz}$.

For the BNS population, both component masses are drawn independently from a Gaussian with mean $1.35\,M_\odot$ and standard deviation $0.15\,M_\odot$, ordered so that $m_1\geq m_2$, with $0.5\,M_\odot<m_2\leq m_1<0.98\,M_{\rm max}$. Tidal deformabilities $\Lambda_i$ are computed for the SLy4 equation of state~\cite{Douchin:2001sv} with \texttt{LALSimulation}~\cite{lalsuite,swiglal} using $M_{\rm max}=2.054\,M_\odot$. BNS spins are uniform on $[-0.05,0.05]$. 

PBH masses follow the log-normal mass function of \Cref{eq:lognormal} with $m_c=1\,M_\odot$ and we use 4 different values of the width: $\sigma=0.3, 0.6, 0.8, 1.2$ and the corresponding constraints on $f_{\rm PBH}$ as reported in \cite{Andres-Carcasona:2024wqk}. PBH binaries are weighted by the merger rate $\mathcal{R}_{\rm PBH,tot}$ of \Cref{eq:EB}, including the suppression factor, and PBH spins are uniform on $[-0.01,0.01]$. 

ABH masses follow the GWTC-3 \textsc{Power Law + Peak} model~\cite{Abbott_2023}, and we use the GWTC-3 median hyperparameters: $\alpha=3.5$, $\beta=1.1$, $m_{\rm max}=88\,M_\odot$, $\delta_m=5.0\,M_\odot$, $\lambda_{\rm peak}=0.038$, $\mu_m=34\,M_\odot$ and $\sigma_m=4.6\,M_\odot$, but lower the minimum mass from the GWTC-3 median of $5.1\,M_\odot$ to $m_{\rm
min}=2.5\,M_\odot$, to allow for an as yet undetected low-mass population that could overlap with PBHs. The binaries are drawn from a proposal distribution, 70\% from this model and 30\% with $m_1$ and $m_2$ log-uniform in $[2.5,100]\,M_\odot$ to make sure the whole range is sampled, and each event is then weighted by the ratio of the model to the proposal density. Note that without this low-mass extension, PBHs and ABHs would be separable by mass alone. ABH spins follow the GWTC-3 default spin model, projected onto the orbital angular momentum. Black holes are assigned a negligible but non-zero tidal deformability, $\Lambda_i=5\times10^{-6}$ so as not to cause numerical issues in the Fisher matrices. 

Fisher matrices are computed for the same network as in \Cref{sec:loc} with a detection threshold of network SNR $\geq 8$ applied. We use the waveform approximant \texttt{IMRPhenomXAS\_NRTidalv2}~\cite{Pratten:2020fqn,Dietrich:2019kaq,Colleoni:2023czp} for all populations.

We place three cuts on the detected population to understand what percentage of each channel could be associated with voids. Firstly, we impose that the total source-frame mass must lie in the region where the populations overlap so that the void localisation is the distinguishing feature rather than just the separation in masses - particularly important for ABHs where the minimum mass is larger than some PBH populations' maximum mass. We will consider two minimum masses - $M_{\rm min}=0.5\,{\rm M_\odot}$ and $M_{\rm min}=1\,{\rm M_\odot}$ - throughout, and we set $M_{\rm tot}<M_*$ with $M_*$ the total mass above which fewer than one PBH merger is expected in voids over an observing time of 10 years. For PBH populations with $m_c=1\,M_\odot$, this gives $M_*=3.79$, 5.94, 5.74 and $3.79\,M_\odot$ for $\sigma=0.3$, 0.6, 0.8 and 1.2 when $M_{\rm min}=0.5\,M_\odot$, and $M_*=3.77$, 5.69, 5.42 and $3.45\,M_\odot$ when $M_{\rm min}=1\,M_\odot$. We notice that $M_*$ peaks for $\sigma=0.6$, as the PBH merger rate is suppressed for larger widths due to the larger effect of the suppression factor in \Cref{eq:EB}. 

Secondly, a BNS can be confused with a black-hole binary only if its tidal deformability parameters are consistent with zero, otherwise we assume that it would be distinguished by a non-zero measurement alone. We therefore require that $\tilde\Lambda=0$ is not excluded at 90\% confidence, where $\sigma_{\tilde\Lambda}$ is propagated from the covariance of $(q,\Lambda_1,\Lambda_2)$.

Finally, the transverse and radial extents of the 90\% 3D localisation region must both be smaller than the void radius $R_v$, assuming void sphericity. For an event at comoving distance $D_c=d_L/(1+z)$ with 90\% sky area $\Delta\Omega_{90}$ (in steradians), we take the transverse $1\sigma$ length scale to be
\begin{equation}
\sigma_\Omega=h\,D_c\,\sqrt{\frac{\Delta\Omega_{90}}{2\pi\ln10}},
\end{equation}
i.e. the radius of a circle with the same area as the $1\sigma$ sky region. The factor of $2\ln10$ translates from the 90\% region quoted to the $1\sigma$ area. The luminosity-distance error $\sigma_{d_L}$ becomes a comoving radial error,
\begin{equation}
\sigma_r=\frac{h\,\sigma_{d_L}}{{\rm d}d_L/{\rm d}D_c},
\end{equation}
where ${\rm d}d_L/{\rm d}D_c\simeq1.63$ at $z=0.3$. The radius of the 90\% localisation region is then
\begin{equation}
a_{90}=2.5\,\max(\sigma_r,\sigma_\Omega),
\end{equation}
where the pre-factor is the 90\% radius of a three dimensional Gaussian and we conservatively choose the larger of the two radii as the radius of the spherical localisation volume. We do not consider the event's position within the void, in the sense that we neglect the fact that the event could have originated from the void boundary, where the dark matter and galaxy content is known to be higher than within the void \cite{Hamaus:2014fma,Sutter:2013}, and potentially even overdense with respect to the background. We leave modelling this more carefully with simulations to future work.

The fraction $P_{{\rm fav},i}(R_v,z)$ is the weighted fraction of population $i$ that is detected and passes all three cuts, with the tidal cut only applied to BNS. The merger rate of channel $i$ in voids of radius $R_v$ is then 
\begin{equation}
\mathcal{R}_i(R_v,z)=\mathcal{R}_{{\rm tot},i}(z)\,P_{{\rm fav},i}(R_v,z).
\end{equation}

\begin{figure}
\centering
\includegraphics[scale=0.53]{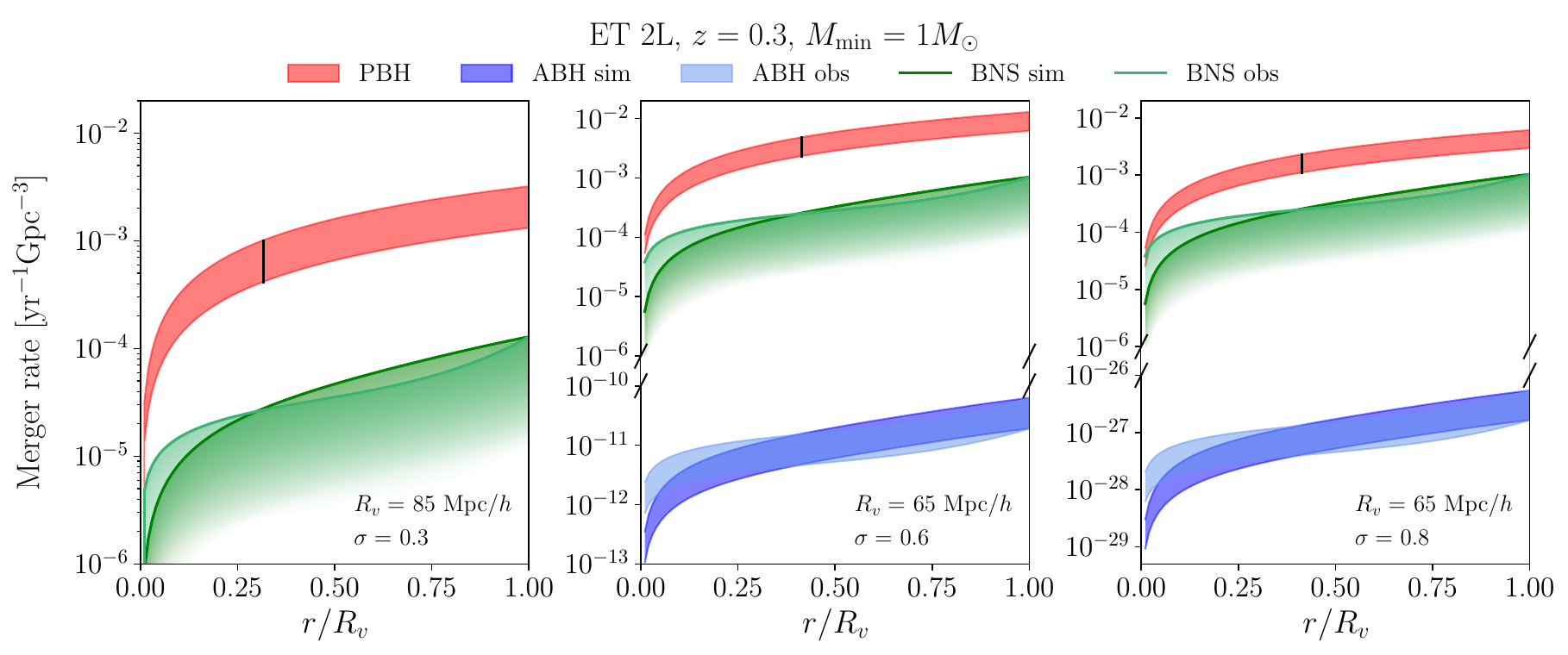}
\caption{The cumulative detectable merger rates inside voids as a function of the normalised void radius for ABHs (blue), BNS (green), and PBHs (red). We show results at redshift $z = 0.3$ for ET in the 2L configuration, PBH mass functions with $M_{\rm min} = 1 M_\odot$, and two different void radii to illustrate the dependence on the void radius. From left to right, the panels present results for a narrow PBH mass function with $\sigma= 0.3$ to a wider one with $\sigma = 0.8$. The black lines within the bands indicate the forecasted best-case error on the luminosity distance $\sigma_{d_L}$ of future GW instruments CE+ET presented in \Cref{sec:loc}. The two curves for ABH and BNS come from considering the observed or simulated CDF in \Cref{fig:CDF}, and the shaded area for the BNS curves illustrates that these are upper limits. Results for the full parameter space are presented in \Cref{app:voidmergersfull}.}
\label{fig:mergers}
\end{figure}

We plot the detectable merger rates in voids as a function of distance from the void centre for PBHs (red), ABHs (blue) and BNS (green) in \Cref{fig:mergers}. For ABHs and BNS, the darker and lighter bands correspond to the rates obtained with the galaxy profile taken from simulations \citep{Sutter:2013} and observations \citep{Ricciardelli:2014vga} respectively, to compute the galaxy CDF (see \Cref{fig:CDF}). The bands correspond to the $1\sigma$ error bars, except for BNS where we show upper limits, as indicated by the fading, since the lower limit on the BNS merger rate is almost always compatible with zero. The merger rates are evaluated at $z = 0.3$ which corresponds to the mean redshift of the BOSS LOWZ survey for which the void size function is well characterised (\Cref{fig:vsf}), for ET in the 2L configuration, and two $R_v$ values (85 Mpc/$h$ in the left panel and 65 Mpc/$h$ in the central and right panels). For the PBH mass distribution we compare different widths of the log-normal mass function centred around $m_c=1\,{\rm M_\odot}$ from $\sigma=0.3$ in the left panel to $\sigma=0.8$ on the right.  Since $\pf=0$ for ABHs when $M_*=3.79\,{\rm M_\odot}$ (as is the case for comparing with the PBH merger rate for $\sigma=0.3$), the resulting ABH merger rates are also 0. We set $f_{\rm PBH}$ in each case to the maximum allowed value according to recent constraints \cite{Andres-Carcasona:2024wqk}, i.e. we use $(\sigma, f_{\rm PBH})=\{(0.3,0.0027),(0.6, 0.0030), (0.8,0.0071),(1.2, 0.018)\}$. In all cases we fix the minimum mass to $1\,{\rm M_\odot}$ to explore the optimally ambiguous super-solar regime where a mass measurement alone at low redshift gives no clues on the origin of the source. Results for the full parameter space are presented in \Cref{app:voidmergersfull} for completeness. The black lines indicate the radius corresponding to the best $\sigma_{d_L}$ of this minimum mass as shown in \Cref{fig:mass_grid_localisation}, showing that the localisation measurements are so precise that one could even hope to identify and distinguish mergers from deep inside the voids. 

The PBH merger rate dominates over ABH and BNS rates for a large part of the parameter space due to the mass cuts and requirement of tidal deformability parameters that could be consistent with zero alone. However, for the cases shown in \Cref{fig:mergers}, imposing that the event be localised to within voids, as well as the void factors $f_{i,v} \cdot V_{\rm frac} \cdot C_{i,v}$ entering \Cref{eq:voidgalBHmerger,eq:earlyR}, drives the distinguishing impact on the merger rate. This demonstrates the power of cross-correlating void catalogues with GW merger events to discriminate between primordial and astrophysical sources at masses $> 1M_\odot$ where a measurement of the mass and tidal deformability alone cannot give insight on the origin of the sources. The width of the PBH band is mainly driven by the uncertainty on $f_{{\rm DM},v}$ and $V_{{\rm frac},v}$.

We note that neutron star - black hole mergers could also be considered within voids, for which the total full sky merger rate is 
$\mathcal{R}_{\rm NSBH, tot}=7.8-140 \,{\rm Gpc^{-3}yr^{-1}}$ \cite{Abbott_2023}, however given the large suppression in the ABH merger rate within voids (due largely to the mass cuts) as shown in \Cref{fig:mergers}, this channel is expected to also be sub-dominant with respect to PBHs. We also assumed that no PBHs contribute to the current estimate of the total astrophysical merger rate in \Cref{eq:voidgalBHmerger}. The total ABH merger rate would necessarily decrease if evidence of a contribution from a different channel were found, thus reinforcing our conclusions.

\section{Event rates and future surveys}
\label{sec:events}

Having seen that PBH merger rates dominate over astrophysical rates at particular void sizes and $z=0.3$, we now determine the event rates for each channel by considering the galaxy survey volumes with which detected merger events can be cross-correlated.

The number of expected events per year is found by integrating the merger rates over void radius and the redshift slice  
\begin{equation}
N_{\rm events} =  \frac{V_{\rm survey}}{\int_{z_{min}}^{z_{max}}\frac{{\rm d}V_c}{{\rm d}z'}{\rm d}z'} \int_{R_{min}}^{R_{max}} \int_{z_{min}}^{z_{max}}\frac{P_{{\rm fav},i}(R_v, z')\mathcal{R}_{i, v}(r,z',R_{v})}{(1+z')}\frac{{\rm d}V_c}{{\rm d}z'}{\rm d}z'\; {\rm d}R_v,
\label{eq:num_events}
\end{equation}
for a given survey volume $V_{\rm survey}$, where $\mathcal{R}_{i, v}$ is given by \Cref{eq:voidgalBHmerger} or \Cref{eq:earlyR} respectively, $R_{min}$ and $R_{max}$ are the minimum and maximum void radii present in the catalogue, and $V_c(z)$ is the full-sky comoving volume enclosed out to redshift $z$ defined by

\begin{equation}
\frac{dV_c}{dz} = 4\pi\, D_C(z)^2 \, \frac{c}{H(z)},
\end{equation}
with
\begin{equation}
D_C(z) = \int_0^{z} \frac{c}{H(z')}\, dz', \qquad H(z) = H_0\sqrt{\Omega_m(1+z)^3+\Omega_\Lambda}.
\end{equation}

We assume a BOSS DR11 LOWZ--like survey with a volume $V_{\rm survey} = 3.6 {\rm Gpc}^3$ \cite{Nadathur:2016nqr}. We first compute the number of events by considering voids in their entirety, i.e. by setting $r=R_v$ and hence $C(r=R_v,R_v) = 1$ in \Cref{eq:voidgalBHmerger} and \Cref{eq:earlyR}. We set $R_{min}$ and $R_{max}$ to the minimum and maximum void radii in the DR11 LOWZ catalogue, and we integrate between $z_{min}=0.15$ and $z_{max}=0.43$ as defined by the DR11 LOWZ catalogue. We account for the redshift dependence of the detectability of each population by running the Fisher analysis as described in \Cref{sec:detectable} at four redshift values in this window in order to produce an interpolating function of $P_{\rm fav, i}(R_v,z)$ that we can integrate over.

\begin{figure}
\centering
\includegraphics[scale=0.65]{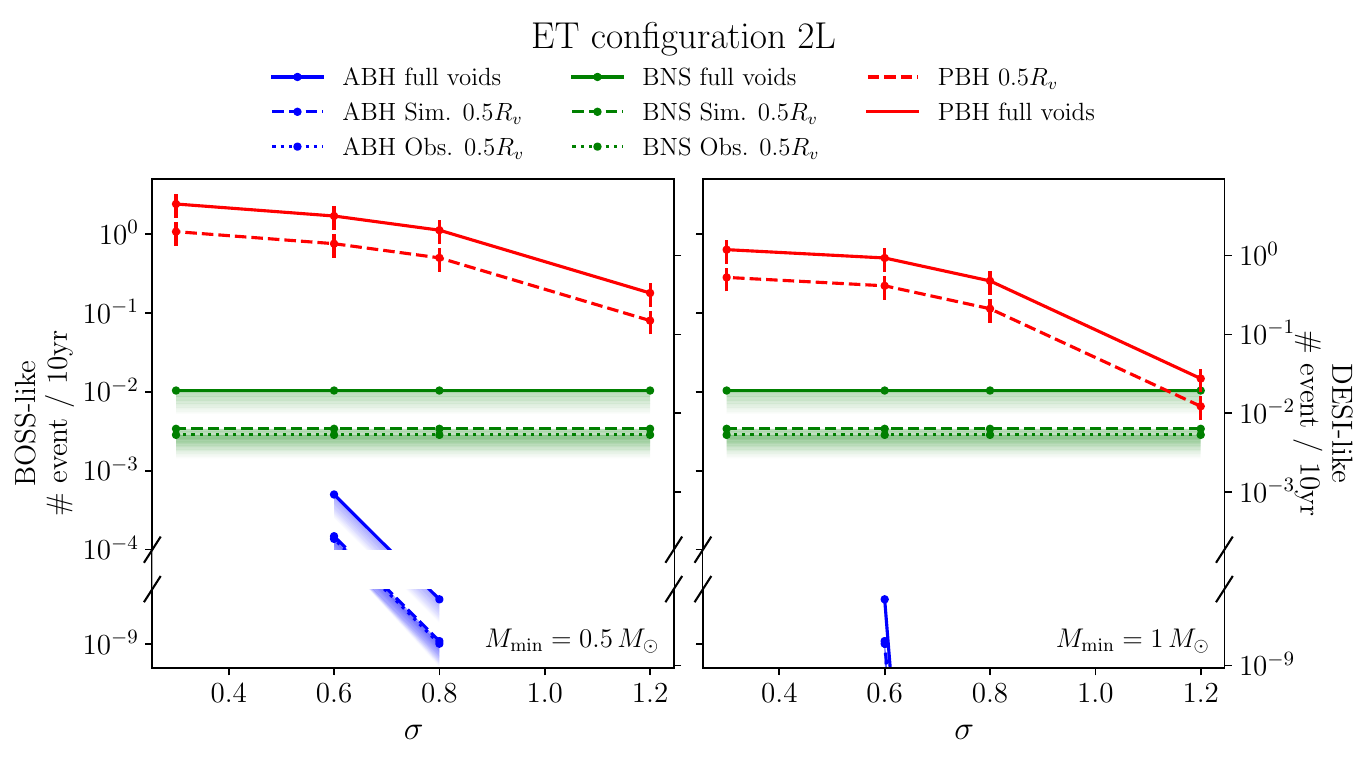}
\caption{Number of event rates as a function of $\sigma$ for two different minimum PBH masses (left and right panels). Red lines show the number of events from PBHs, while blue and green lines show upper limits for ABHs and BNS. The solid lines correspond to fixing $r=R_v$ when computing the CDF (thus CDF=1 in all cases), while dashed and dotted lines present results when considering only the inner half of the voids where differences between the DM and galaxy CDFs are enhanced.}
\label{fig:numbers}
\end{figure}

The results are presented by the solid lines in \Cref{fig:numbers} for $M_{\rm min}=$ 0.5$M_\odot$ (left panel) and 1$M_\odot$ (right panel). We present the number of events per 10 years as a function of the width of the PBH mass function $\sigma$. The PBH and ABH event rates (in red and blue) depend on the mass function width (via the higher mass cut imposed by the PBH mass function for ABHs), which is not the case for BNS since their masses already overlap with those of the PBH channel. For the case of $m_{\rm min}=1\,{\rm M_\odot}$, the PBH event rates dominate astrophysical rates in all cases except for mass functions with $\sigma \gtrsim 1.2$. However, the event rates are very low. Even for the case which predicts the largest PBH event rate ($\sigma=0.3$ and $m_{\rm min}= 0.5\,{\rm M_\odot}$), the expected number of PBH events is $\sim$1 per 10 years. 

The event rates increase when considering a larger survey such as DESI BGS \cite{DESI,DESI_BGS}. DESI BGS covers a final volume of roughly 8 Gpc$^3$ between $z_{min}=0.05$ and $z_{max}=0.45$ \cite{DESI_BGS} which can increase the expected PBH event rate to roughly 4 per 10 years as is shown by the right-hand y-axis in \Cref{fig:numbers}. This is an estimate, since the DESI VSF for the full BGS volume has not yet been measured, but it demonstrates the potential of future, larger, low-redshift surveys for identifying potential PBH merger events in voids.

We also exploit the fact that the dark matter and galaxy CDFs differ maximally at $r\approx 0.5 R_v$, and we calculate the associated number of event rates when considering only the inner half of voids, i.e. we compute the CDF entering the merger rates as ${\rm CDF}(r = 0.5 R_v,R_v)$ when performing the integral over $R_v$ in \Cref{eq:num_events}. The results are shown by the dashed and dotted lines in \Cref{fig:numbers} where the dashed curves are obtained using the CDF from simulations and the dotted curves are from observations. While this decreases the total number of events as we effectively restrict to a smaller volume, this can slightly enhance the difference in the expected observed event rates coming from astrophysical sources and PBHs.

\begin{figure}
\centering
\includegraphics[scale=0.7]{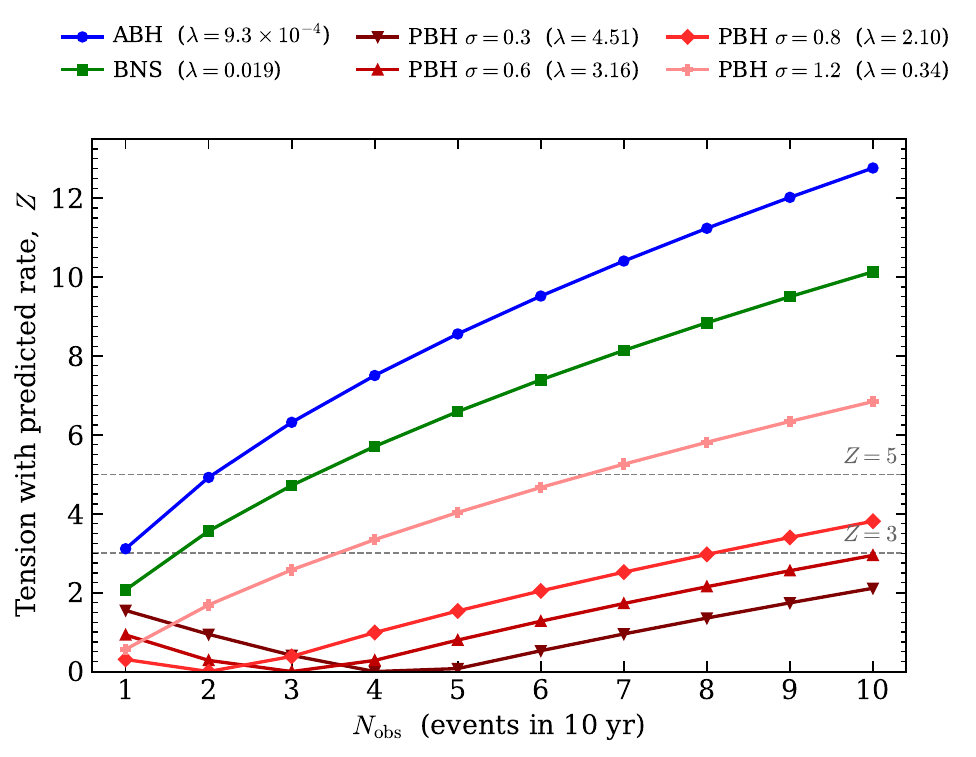}
\caption{Tension with predicted event rate $Z$ as a function of observed number of events over a 10 year period, assuming ET-2L sensitivity and access to a DESI BGS-like void catalogue. Points above the grey dashed lines show that that channel's predicted event rate is disfavoured at the 3 and 5$\sigma$ levels. The predicted rates are taken from the upper bound in each case and reported in the legend with $\lambda$.}
\label{fig:consistency}
\end{figure}

The main conclusion from \Cref{fig:numbers} is that the expected number of observed GW events coming from voids is dominated in most cases by PBH mergers, especially for narrow mass functions. If multiple GW events from within voids, with poorly measured $\Lambda$ and total masses less than $M_{*,{\rm max}}\sim6\,{\rm M_\odot}$ are detected, there are two conclusions that could be drawn. Firstly, since the BNS and ABH event rates are always much lower than 1 per 10 years for both BOSS- and DESI-like surveys, the detection of a GW event associated via its localisation volume with a void would be disfavoured as having an astrophysical origin according to the event rates we predict here. We show in \Cref{fig:consistency} the tension between each channel's event rate prediction from \Cref{fig:numbers} with an observed number of events in voids over 10 years. We assume that the events are independent and therefore follow Poisson statistics, and quantify the tension by the Gaussian-equivalent significance $Z$, defined from the two-sided Poisson $p$-value as $Z = \Phi^{-1}(1 - p/2)$, where $\Phi$ is the standard normal cumulative distribution. Values are quoted in units of standard deviations, not to be confused with the width $\sigma$ of the PBH mass function. We find that 2 observed events disfavour the BNS channel at the $Z=3\sigma$ level, and disfavour the ABH channel at the $Z=5\sigma$ level. The BNS channel would become disfavoured at the $Z=5\sigma$ level with 4 observed events. Secondly, since the expected PBH event rate decreases with the width of the mass function, multiple GW events from within voids could constrain this parameter. For example, with 4 observed events a PBH mass function with width $\sigma=1.2$ would be disfavoured at the $Z=3\sigma$ level, and with 10 events only the narrowest mass function with $\sigma=0.3$ predicts an event rate high enough to be fully consistent to within $Z=3\sigma$. The predicted rates are taken from the upper bound in each case and reported in the legend with $\lambda$, which is the value that enters the Poisson event rate formula.

\section{Discussion and conclusions}
\label{sec:concl}

In this paper we explored the potential of future GW detectors ET and CE, which will be able to localise merger events with exquisite precision, to discriminate between astrophysical and primordial channels by analysing merger events that come from cosmic voids. We showed that the localisation precision will be good enough to isolate merger events occurring within the large voids of low redshift large galaxy survey catalogues such as BOSS LOWZ, as well as those expected to be found with ongoing surveys such as DESI BGS. Assuming that astrophysical compact objects reside within galaxies and thus follow the galaxy distribution while PBHs trace the dark matter distribution, we compared merger rates within voids between channels in order to distinguish them. Comparing only events that would not otherwise be distinguished based on their mass or tidal deformability parameters, we showed that the expected detectable merger rate of primordial objects is dominant over astrophysical channels. This demonstrated the additional gain in discriminating power obtained when cross-correlating GW events with voids.

We then showed that the expected event rate associated with these mergers is low, and that large survey volumes will be necessary to detect $1-5$ events over a 10 year period if there are events coming from the PBH channel. The event rates associated to ABHs and BNS are, however, always much lower than 1 per 10 years. Detecting just 2 events with total masses below $6\,{\rm M_\odot}$, consistent-with-zero tidal deformability parameters, and localised within voids, would be disfavoured as having been produced by BNS and ABH channels at the 3 and $5\sigma$ levels respectively.

We note that void galaxy density profiles, and thus the galaxy CDFs, suffer from the well-known completeness issue at the low-mass end of the galaxy mass function (see e.g. \cite{Ricciardelli:2014vga}). In observations this arises from limitations in detecting faint, low-mass galaxies, while in simulations this comes from resolution limits. Future deeper observations targeting existing void catalogues, or using simulations to systematically assess the impact of resolution on the simulated void galaxy density profile (see \cite{Kreckel_2011} for efforts in that direction) could improve the robustness of our results, and we leave a full investigation for future work.

Finally, this work relies on values and fitting functions from the literature for the fractions of dark matter and galaxies residing in voids ($f_{{\rm DM},v}$ and $f_{{\rm gal},v}$), as well as for the radial density profiles used to construct the CDFs. These quantities were derived in separate studies, based on void catalogues built from different tracers. A fully self-consistent and more precise analysis would require estimating all of them from a single void catalogue constructed from galaxies. Indeed, there is evidence that the VSF of voids identified in the DM field contains far fewer large voids than that obtained from the galaxy field \cite{Sutter:2013DMV,Verza:2022qsh,Massara_2022}, implying that large galaxy voids may consist of several smaller DM voids. Accounting for this effect would increase $f_{{\rm DM},v}$ and modify the DM CDF in a way that could further enhance the difference between the PBH and ABH/BNS merger rates in voids. We defer such precise forecasts to future work.

We conclude that, in this initial study, we have found that there is potential to contribute an additional distinguishing signature between astrophysical and primordial GW merger events by associating them with cosmic voids. The volume of future galaxy surveys will determine how many events we can hope to detect, and improved simulations will enable us to draw realistic prospects for distinguishing between these channels.

\acknowledgments{We thank Pauline Vielzeuf for useful discussions about cosmic voids. TL acknowledges support from the European Research Council (ERC) Consolidator Grant 864361 (CosmicWeb), and from the Italian Ministry of University and Research (MUR) under the FARE 2020 programme CosmicNodes (grant no. R20S99FS3J, CUP H45E21000490001). PC was supported for part of this project by ERC Starting Grant No.~945155--GWmining, Cariplo Foundation Grant No.~2021-0555, MUR PRIN Grant No.~2022-Z9X4XS, MUR Grant ``Progetto Dipartimenti di Eccellenza 2023-2027'' (BiCoQ), and the ICSC National Research Centre funded by NextGenerationEU.}

\FloatBarrier
\appendix

\section{Merger rates in voids across the parameter space}
\label{app:voidmergersfull}

\begin{figure}
\centering
\includegraphics[width=0.95\textwidth]{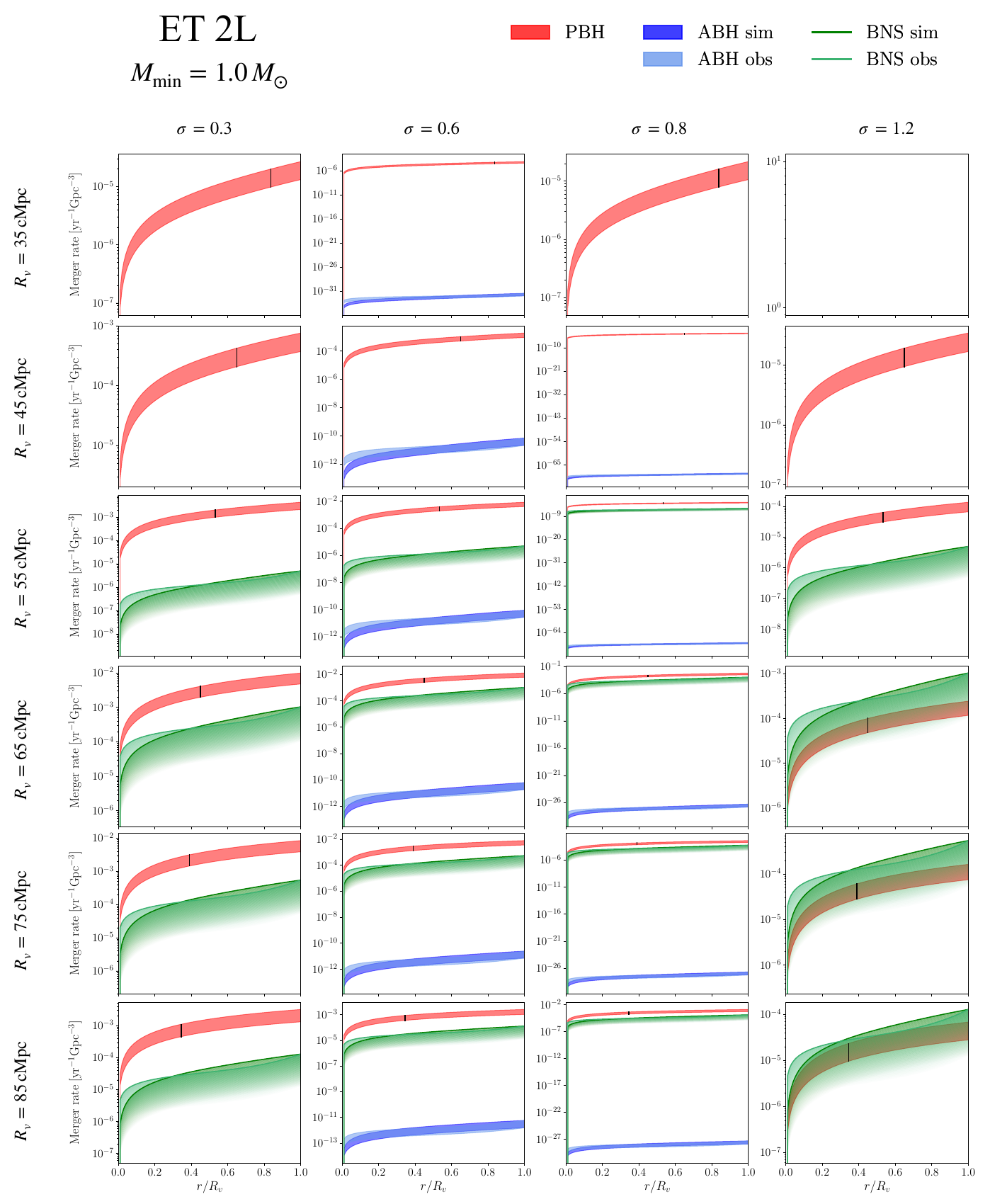}
\caption{Detectable merger rates localised to voids at $z=0.3$ for ET in the 2L configuration, and for $M_{\rm min} = 1 M_\odot$. As in the main text, PBHs are shown in red, ABHs in blue and BNS in green. Columns show results when varying $\sigma$, and rows when varying $R_v$ for radii above the best-case $\sigma_{d_L}$ corresponding to $M_{\rm min}=1M_\odot$.}
\label{fig:mergerrates2L1Msun}
\end{figure}

\begin{figure}
\centering
\includegraphics[width=0.95\textwidth]{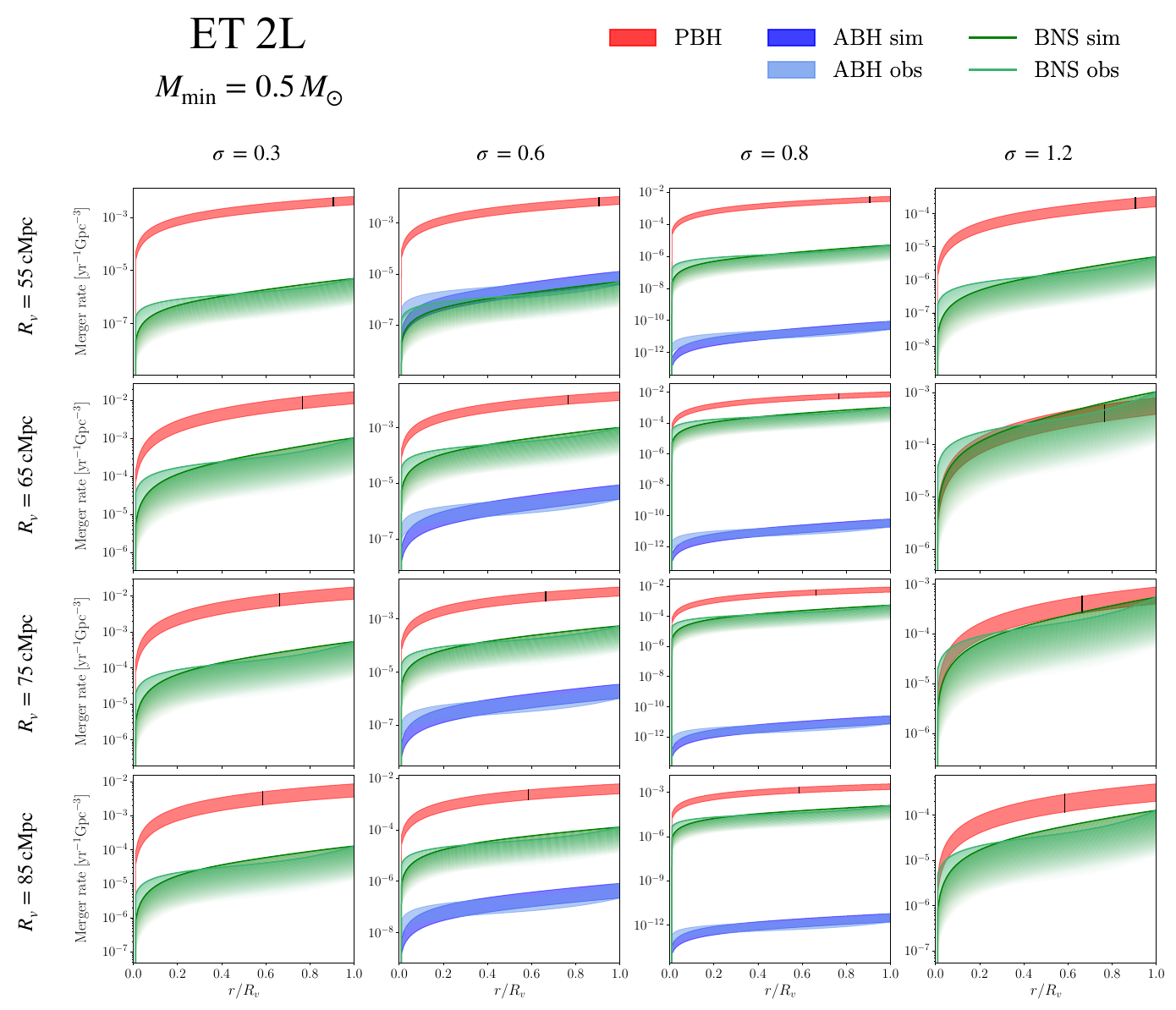}
\caption{Same as \Cref{fig:mergerrates2L1Msun} for $M_{\rm min} = 0.5 M_\odot$.}
\label{fig:mergerrates2L05Msun}
\end{figure}

\begin{figure}
\centering
\includegraphics[width=0.95\textwidth]{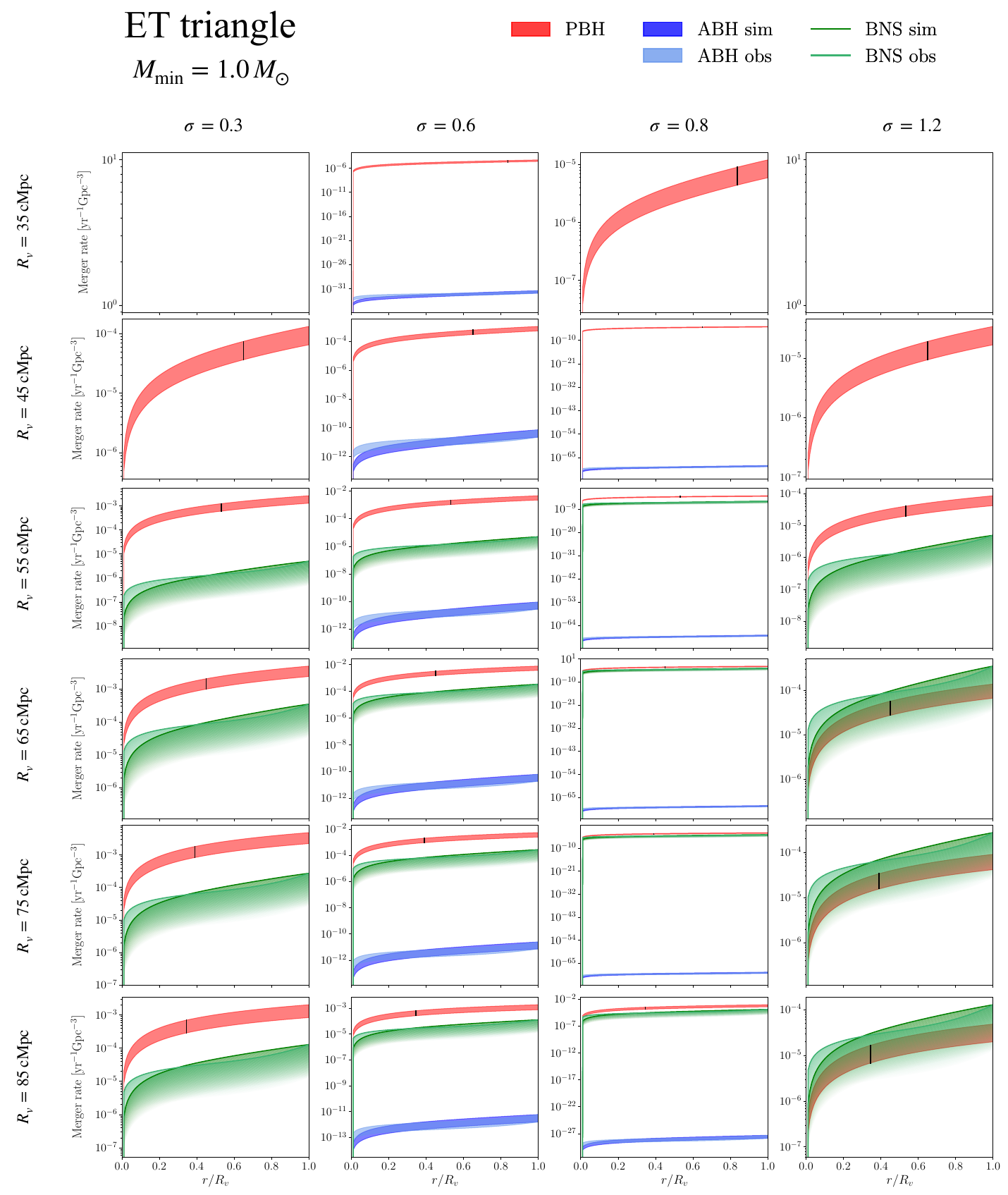}
\caption{Same as \Cref{fig:mergerrates2L1Msun} for ET in the triangle configuration.}
\label{fig:mergerratesT1Msun}
\end{figure}

\begin{figure}
\centering
\includegraphics[scale=0.75]{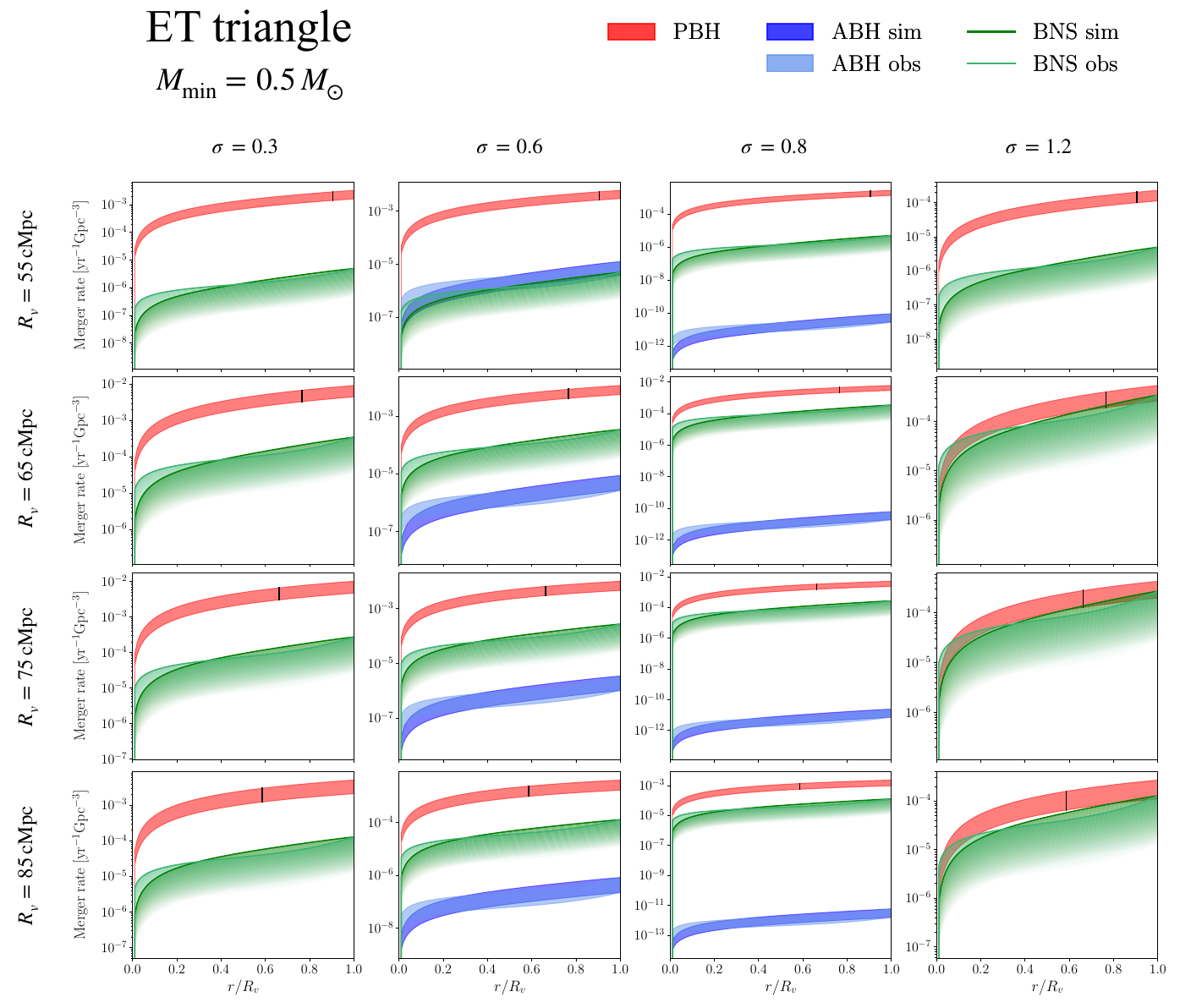}
\caption{Same as \Cref{fig:mergerratesT1Msun} for $M_{\rm min} = 0.5 M_\odot$.}
\label{fig:mergerratesT05Msun}
\end{figure}

This appendix presents the complete results for the merger rates inside voids for ET in the 2L (\Cref{fig:mergerrates2L1Msun,fig:mergerrates2L05Msun}) and triangle (\Cref{fig:mergerratesT1Msun,fig:mergerratesT05Msun}) configurations, each time for $M_{\rm min}=1$ and 0.5$M_\odot$ respectively, for all $\sigma$, and all $R_v$ values larger than the best-case $\sigma_{d_L}$ presented in \Cref{sec:loc}. While the ET configuration has little impact on the results, there is a clear dependence on $\sigma$ at fixed $R_v$ and on $R_v$ at fixed $\sigma$. With the exception of $\sigma=1.2$, the PBH merger rates are always dominant. The ABH merger rates are always very subdominant. On the other hand, BNS and PBH merger rates can be comparable. We note, however, that the difference between the rates expected from different channels is often due to the upper mass cut imposed by the PBH mass function, or by constraints on the tidal deformation parameters in the case of BNS, which both enter $\pf$, rather than to the constraints on void localisation or the void dark matter and galaxy content. Examples of cases where it is the void cross-correlation that has the distinguishing power, notably for super-solar mass PBHs, are shown in the main text. 

\FloatBarrier
\bibliography{references}
\end{document}